\documentclass[final,5p,times,twocolumn,numbers]{elsarticle} 

\usepackage{amsmath,amssymb,amsfonts}%
\usepackage{physics}
\usepackage{xspace}
\usepackage{upgreek}
\usepackage{hyperref}
\usepackage{gensymb}
\usepackage{lineno}
\usepackage{siunitx} 
\hypersetup{
    colorlinks=true,
    linkcolor=blue,
    citecolor=blue,
    urlcolor=blue
}
\usepackage{stfloats}   
\newcommand{\fbinv}{\ensuremath{\,\mathrm{fb}^{-1}}\xspace}

\newcommand{\GeV}{\ensuremath{\,\mathrm{GeV}}\xspace}
\newcommand{\TeV}{\ensuremath{\,\mathrm{TeV}}\xspace}
\newcommand{\atlaslumi}{\ensuremath{36.1\fbinv}\xspace}

\newcommand{\diff}{\ensuremath{\mathrm{d}}\xspace}

\newcommand{\PZ}{\ensuremath{\mathrm{Z}}\xspace}

\newcommand{\Zgamma}{Z/\ensuremath{\mathrm{\gamma}^*}\xspace}

\newcommand{\thetaw}{\ensuremath{\theta_{\mathrm{W}}}\xspace}
\newcommand{\mz}{\ensuremath{m_{\PZ}}\xspace}
\newcommand{\wz}{\ensuremath{\varGamma_\PZ}\xspace}

\newcommand{\mll}{\ensuremath{Q}\xspace}
\newcommand{\yll}{\ensuremath{y}\xspace}
\newcommand{\absyll}{\ensuremath{\abs{\yll}}\xspace}
\newcommand{\hats}{\ensuremath{\hat{s}}\xspace}
\newcommand{\haty}{\ensuremath{\hat{y}}\xspace}
\newcommand{\hatxone}{\ensuremath{\widetilde{x_1}}\xspace}
\newcommand{\hatxtwo}{\ensuremath{\widetilde{x_2}}\xspace}

\newcommand{\dsigmadmll}{\ensuremath{\diff\sigma/\diff Q}\xspace}

\newcommand{\lightcones}{\ensuremath{q^{\pm}}\xspace}
\newcommand{\forwardlightcone}{\ensuremath{q^+}\xspace}
\newcommand{\backwardlightcone}{\ensuremath{q^-}\xspace}

\newcommand{\dtype}{\ensuremath{d}-type\xspace}

\NewDocumentCommand{\coef}{m m o}{%
  \ensuremath{#1^{#2}\IfValueT{#3}{_{\mathrm{#3}}}}\xspace}

\newcommand{\cmunu}{\coef{c}{\mu\nu}}
\newcommand{\dmunu}{\coef{d}{\mu\nu}}

\newcommand{\cmunuLR}{\ensuremath{\cmunu_{f,\mathrm{L/R}}}}

\ExplSyntaxOn
\clist_map_inline:nn { c, d }
  {
    \clist_map_inline:nn { TY, TX, XX, YY, XY, XZ, YZ }
      {
        \cs_new_protected:cpn { #1 \str_lowercase:n {##1} } { \coef {#1} {##1} }
      }
  }
\ExplSyntaxOff

\newcommand{\flavorleft}{\ensuremath{{f, \mathrm{L}}}}
\newcommand{\flavorright}{\ensuremath{{f, \mathrm{R}}}}
\newcommand{\cohoh}{\ensuremath{c^{00}}\xspace}
\newcommand{\cthree}{\ensuremath{c^{33}}\xspace}
\newcommand{\cohthree}{\ensuremath{c^{03}}\xspace}
\newcommand{\cthreeoh}{\ensuremath{c^{30}}\xspace}
\journal{Physics Letters B}

\begin{document}

\begin{frontmatter}

\title{Rapidity dependence of quark-sector Lorentz violations in Drell\textendash Yan production}
\author[mit,mit_16]{Jorian Benke}
\ead{jbenke@mit.edu}
\author[mit,bowdoin]{Benjamin Su}
\ead{bsu@bowdoin.edu}
\author[mit]{David Walter}
\ead{david_w@mit.edu}
\author[IP2I]{Kenneth Long}
\ead{kenneth.long@cern.ch}
\author[mit]{Christoph Paus}
\ead{paus@mit.edu}

\affiliation[mit]{
        organization={Department of Physics and Laboratory for Nuclear Science, Massachusetts Institute of Technology},
        addressline={77 Massachusetts Ave}, 
        city={Cambridge},
        state={Massachusetts},
        postcode={02139}, 
        country={USA}}
\affiliation[mit_16]{
        organization={Department of Aeronautics and Astronautics, Massachusetts Institute of Technology},
        addressline={77 Massachusetts Ave}, 
        city={Cambridge},
        state={Massachusetts},
        postcode={02139}, 
        country={USA}}
\affiliation[bowdoin]{
    organization={Bowdoin College},
    addressline={255 Maine Street}, 
    city={Brunswick},
    state={Maine},
    postcode={04011}, 
    country={USA}}
\affiliation[IP2I]{
    organization={Institut de Physique des 2 Infinis de Lyon},
    addressline={4 Rue Enrico Fermi}, 
    city={Villeurbanne},
    postcode={69100}, 
    country={France}}

\begin{abstract}
We calculate the cross section for neutral-current Drell\textendash Yan production in the presence of Lorentz violation differentially in the mass and rapidity (\yll) of the lepton pair. The violation is described by renormalizable CPT-preserving quark operators of the Standard Model Extension. The deviation from the Standard Model grows exponentially with \absyll. Projections based on previous calculations, which integrate over rapidity, overestimate the sensitivity of measurements with limited acceptance. For proton-proton collisions at $\sqrt{s}=13$\TeV, restricting the measurement to $\absyll \leq 2.5$ weakens the projected limits on the Lorentz-violating coefficients by more than an order of magnitude for the up and down quarks and by a factor of three for the charm, strange, and bottom quarks. Measurements which keep the sign of \yll are additionally sensitive to the coefficients $\ctx_f$, $\cty_f$, $\dtx_f$, and $\dty_f$. We present the first projected limits for $\dtx_f$ and $\dty_f$, and the first projections for  $\ctx_f$ and $\cty_f$ at the LHC. 
\end{abstract}

\end{frontmatter}

\section{Introduction}
\label{sec:introduction}

Lorentz invariance is a key assumption of the Standard Model (SM) and any deviation from it would be a clear signature of new physics. Small violations of Lorentz and CPT symmetries appear in some quantum gravity~\cite{Gambini_1999} and string theories~\cite{Kosteleck1989} at high energies, but may be observable at energy scales below the Planck mass~\cite{Pospelov_2014}. Lorentz violations can be examined through the theoretical framework of the SM Extension (SME), an effective field theory (EFT) which adds generic Lorentz- and CPT-violating terms to the SM Lagrange density~\cite{Colladay_1997,Colladay_1998}. Neutral-current Drell\textendash Yan (DY) production directly probes the effects of Lorentz violation on the initial-state quarks for both the left- and right-handed chiral quark fields. The leading-order DY cross section is fully described by the mass, rapidity, and one decay angle of the final-state leptons. However, existing calculations of Lorentz violation in the minimal SME only characterize the mass dependence through \dsigmadmll~\cite{Kostelecky_2020,Lunghi_2021}. This paper examines the impact of Lorentz violations on the differential cross section of neutral-current DY production versus rapidity. 

Section~\ref{sec:prev_work} introduces the SME coefficients and the leading-order description of DY production from Refs.~\cite{Kostelecky_2020,Lunghi_2021}. In Sec.~\ref{section:rapidity_derivation}, we derive the cross section differential in the mass \mll and rapidity \yll of the lepton pair. We find that the Lorentz-violating deviation grows exponentially with \absyll, and that its dependence on the sign of \yll gives access to $\ctx_f$, $\cty_f$, $\dtx_f$, and $\dty_f$. Section~\ref{sec:projetions} quantifies the loss of sensitivity for a measurement restricted to $\absyll < 2.5$ and gives projections for the newly accessible coefficients.

\section{Drell\textendash Yan production in the SME} \label{sec:prev_work}
In the SME, each Lorentz-violating operator is contracted with a coefficient that acts as a fixed background tensor~\cite{Colladay_1997,Colladay_1998}. The coefficients transform like tensors under a change of coordinates, so physics does not depend on the observer, but stay fixed when the system itself is rotated or boosted. These coefficients could physically arise  from spontaneous symmetry breaking in an underlying theory~\cite{Kosteleck1989}. They are taken to be constant in spacetime which conserves energy and momentum. A laboratory on Earth changes its orientation relative to the background of spacetime so the coefficient's components, and  their effects, vary with sidereal time. We focus on the quark operators of mass dimension four in the minimal SME, which are CPT-even. The coefficients, \cmunu and \dmunu, modify the kinetic term of each quark flavor $f$ as

\begin{equation} \label{eq:SME_kinetic_term}
  \mathcal{L}^{\mathrm{CPT}+} = \frac{1}{2} i \overline{\psi}(\eta^{\mu \nu} + \cmunu  + \dmunu \gamma_5)\gamma_{\mu}  \overleftrightarrow{\partial_{\nu}}\psi \, ,
\end{equation} 

where $\psi_f$ is the Dirac field of quark flavor $f$, $\overline{\psi}_f$ its Dirac adjoint, $\eta^{\mu\nu}$ the Minkowski metric, and $A \overleftrightarrow{\partial_{\nu}} B \equiv A\,\partial_\nu B
- (\partial_\nu A)\,B$. The coefficients $c_f^{\mu\nu}$ and $d_f^{\mu\nu}$ can
be taken as traceless and symmetric. They can be written equivalently as coefficients for the left- and right-handed quark fields,

\begin{equation} \label{eq:handed_coeffs}
  \cmunu_\flavorleft = \cmunu_f + \dmunu_f, \quad \cmunu_\flavorright = \cmunu_f - \dmunu_f\, ,
\end{equation}

with $f$ specifying the quark flavor. For each quark generation there are three independent \cmunu, \dmunu. The left-handed coefficients, $\cmunu_\flavorleft$, are an SU(2) doublet and the right-handed coefficients, $\cmunu_\flavorright$, are two singlets. 

Coefficients are typically reported in the Sun-centered frame (SCF)~\cite{Ref_LIV_tables}, with a time coordinate $T$ and spatial coordinates $X$, $Y$, and $Z$. In this frame, $Z$ is parallel to the rotation axis of the Earth, $X$ points towards the intersection of the ecliptic and celestial planes on January 1, 2000, and $Y$ completes the basis. In the laboratory frame, the components are labeled by $\mu,\nu \in \{0,1,2,3\}$ and the $z$ axis is along the beam. Only \cohoh, \cthree, and $\cohthree = \cthreeoh$ enter the cross sections considered here. As the Earth rotates, the beam direction changes in the SCF and these components vary with sidereal time. The term for $\cthree_f$ oscillates at the sidereal frequency through $\cxz_f$ and $\cyz_f$ and at twice that frequency through $\cxy_f$ and $\cxx_f - \cyy_f$. The component $\cohthree_f$ oscillates at the sidereal frequency through $\ctx_f$ and $\cty_f$. The oscillation frequencies are present in the corresponding \dtype coefficients. The remaining SCF components, $c^{TT}_f$, $c^{TZ}_f$, $c^{ZZ}_f$, and $\cxx_f + \cyy_f$, give contributions that are constant in time. 

The leading-order cross section for neutral-current DY production in the presence of these coefficients was derived for photon exchange in Ref.~\cite{Kostelecky_2020} and extended to \PZ exchange and \Zgamma interference in Ref.~\cite{Lunghi_2021}. The modified dispersion relation changes the momenta of the colliding quarks, $k_i$, to

\begin{equation} \label{eq:parton_momenta}
    k^\mu_i = x_i\bigl(p^\mu_i - \cmunuLR\,(p_i)_{\nu}\bigr)\, ,
\end{equation}

where $x_i$ are the momentum fractions, $p^\mu_{1,2} = E_p(1, 0, 0, \pm 1)$ are the proton momenta, and $s = 4E_p^2$ is the squared center-of-mass energy. The mass squared of the lepton pair produced by the two quarks is $\hats = (k_1 + k_2)^2 = x_1 x_2s$ in the SM. With the modified momenta, it is

\begin{equation} \label{eq:hats}
\begin{aligned}
    \hats =&\ x_1x_2s \biggl( 1 - \frac{1}{2x_1 x_2} ([x_1 + x_2]^2 \cohoh \\
    &+ [x_1 - x_2]^2 \cthree - 2[x_1^2 - x_2^2] \cohthree) \biggr)\, ,
\end{aligned}
\end{equation}

to first order in the coefficients. The modified quark current rescales the partonic cross section by $1 - \cohoh + \cthree$. The hadronic cross section is then

\begin{equation} \label{eq:total_xsec}
\begin{aligned}
\sigma =&\ \frac{4\pi \alpha^2}{9} \int \diff x_1 \diff x_2 \sum_f
\bigl[f_f(x_1) f_{\bar f}(x_2) + f_f(x_2) f_{\bar f}(x_1) \bigr] \\
& \times [A_\flavorleft(\hats)\hats \bigl(1 - c^{00}_\flavorleft + c^{33}_\flavorleft\bigr)
+ (\mathrm{L} \leftrightarrow \mathrm{R})]\, ,
\end{aligned}
\end{equation}

where $f_f$ and $f_{\bar f}$ are the quark and antiquark parton distribution functions (PDFs) evaluated at the factorization scale $\mu_{\mathrm{F}} = \sqrt{\hats}$. $\mathrm{L} \leftrightarrow \mathrm{R}$ indicates an identical expression with the corresponding chirality coefficients. Using $\hats \equiv Q^2$ the prefactor is 

\begin{equation} \label{eq:prefactor}
\begin{aligned}[t]
 A_\flavorleft(Q^2) \equiv &\ \frac{e_f^2}{2 \mll^4} \\
&+ \frac{1 - \mz^2/\mll^2}{(Q^2 - \mz^2)^2 + \mz^2 \wz^2} \left( \frac{1 - 4 \sin^2\thetaw}{4 \sin^2\thetaw \cos^2\thetaw} \right) e_f g_\flavorleft \\
&+ \frac{1}{(Q^2 - \mz^2)^2 + \mz^2 \wz^2} \frac{1 + (1 - 4 \sin^2\thetaw)^2}{32 \sin^4\thetaw \cos^4\thetaw} g^2_\flavorleft\, ,
\end{aligned}
\end{equation}

which contains the photon, interference, and \PZ contributions. Here \mz and \wz are the \PZ mass and width, \thetaw is the electroweak mixing angle, $g_\flavorleft = I_3 - e_f\sin^2\thetaw$ and $g_\flavorright = -e_f\sin^2\thetaw$ are the couplings of the quark to the \PZ boson, $I_3$ is the third component of its weak isospin, and $e_f$ is the quark electric charge.

The PDFs themselves can depend on the coefficients. This dependence has not been calculated, and as in Refs.~\cite{Kostelecky_2020,Lunghi_2021}, we neglect it and use the conventional PDFs. The results below are thus the kinematic effects of the coefficients on the hard scattering.

Refs.~\cite{Kostelecky_2020,Lunghi_2021} obtain the mass spectrum by imposing $\delta(\mll^2-\hats)$ in Eq.~\eqref{eq:total_xsec} and integrating over the remaining momentum fraction, or equivalently, over all rapidities. With $\tau=\mll^2/s$ and to first order in the coefficients, we find

\begin{equation} \label{eq:1d_xsec}
\begin{aligned}
 \frac{\diff\sigma}{\diff Q^2}
 =&\ \frac{4\pi\alpha^2}{9}
 \sum_f A_\flavorleft(Q^2)
 \int_\tau^1 \diff x\,\frac{\tau}{x} \\
 &\times \biggl\{
   f_f(x)f_{\bar f}(\tau/x) + f_{\bar f}(x)f_f(\tau/x) \\
 &\quad + \Bigl[
   \Bigl(x+\frac{\tau}{x}\Bigr)c^{00}_\flavorleft
  +\Bigl(x-\frac{\tau}{x}\Bigr)c^{33}_\flavorleft
 \Bigr] \\
 &\quad \times \bigl[
   f_f(x)f'_{\bar f}(\tau/x)
  +f_{\bar f}(x)f'_f(\tau/x)
 \bigr] \biggr\}
 + (\mathrm{L}\leftrightarrow\mathrm{R})\, ,
\end{aligned}
\end{equation}

where the first line in braces is the SM result and $f'$ denotes the derivative of a PDF with respect to its argument. The \cohthree contribution vanishes by beam-exchange symmetry. Both PDF-derivative terms in Eq.~\eqref{eq:1d_xsec} agree with Eq.~(4.18) of Ref.~\cite{Kostelecky_2020} and Eq.~(3.15) of Ref.~\cite{Lunghi_2021}. The additional factor of $2(1+x^2/\tau)\cohoh$ multiplying the undifferentiated PDF product in Refs.~\cite{Kostelecky_2020, Lunghi_2021} is inconsistent with our derivation.

\section{Rapidity dependence} \label{section:rapidity_derivation}

To retain the rapidity, we change variables in Eq.~\eqref{eq:total_xsec} from the momentum fractions $(x_1, x_2)$ to the mass squared and rapidity of the lepton pair ($\mll^2$, \yll). Both are naturally expressed through the light-cone components $\lightcones = q^0 \pm q^3$ of the momentum $q^\mu$ of the pair,

\begin{equation} \label{eq:mass_rapidity}
  \mll^2 = \forwardlightcone\backwardlightcone - q_\mathrm{T}^2 , \qquad
  \yll = \frac{1}{2}\ln\frac{\forwardlightcone}{\backwardlightcone} ,
\end{equation}

where $q_\mathrm{T}$ is the transverse momentum of the pair. At leading order the pair carries the momentum of the incoming quark and antiquark, $q^\mu = k^\mu_1 + k^\mu_2$, and Eq.~\eqref{eq:mass_rapidity} gives the mass squared \hats and rapidity \haty that they produce. In the SM, the quark momenta are $k^\mu_i = x_i p^\mu_i$, so each quark moves along a single light-cone direction and the pair has no transverse momentum. This gives the familiar leading-order relations $\hats = x_1x_2s$ and $\haty = y_0 \equiv \frac{1}{2}\ln(x_1/x_2)$. With the Lorentz-violating momenta of Eq.~\eqref{eq:parton_momenta}, the quarks no longer satisfy $k^2 = 0$, and each acquires a small component along the opposite light-cone direction. The light-cone components of the pair become

\begin{align}
  \forwardlightcone &= E_p\bigl[(2 - \cohoh + \cthree)\,x_1
      - (\cohoh + \cthree + 2\cohthree)\,x_2\bigr] , \label{eq:forwardlc} \\
  \backwardlightcone &= E_p\bigl[(2 - \cohoh + \cthree)\,x_2
      - (\cohoh + \cthree - 2\cohthree)\,x_1\bigr] . \label{eq:backwardlc}
\end{align}

The pair can also acquire a transverse-momentum dependence which is first order in the coefficients, but it enters the mass only through $q_\mathrm{T}^2$ which is second order. The product $\forwardlightcone\backwardlightcone$ reproduces \hats in Eq.~\eqref{eq:hats}, and the rapidity of the pair is

\begin{equation} \label{eq:haty}
  \haty = y_0 + \frac{1}{2}\sinh(2y_0)\,(\cohoh + \cthree) - \cosh(2y_0)\,\cohthree
\end{equation}

to first order in the coefficients.

Since four-momentum is conserved in the hard scattering, the lepton pair has the mass and rapidity of the quark pair, \hats and \haty. The measured values are imposed by inserting $\delta(Q^2 - \hats)\,\delta(\yll - \haty)$ into Eq.~\eqref{eq:total_xsec}. The change of variables from $(x_1, x_2)$ to $(Q^2, \yll)$ introduces the Jacobian $s(1 - \cohoh + \cthree)$ which cancels the factor from the modified quark current in Eq.~\eqref{eq:total_xsec}. The $\delta$-function constraints are satisfied by momentum fractions $\widetilde{x_i} = x_i(1 + \Delta_i)$ which differ from the SM values $x_{1,2} = \sqrt{\tau}\,e^{\pm\yll}$ by

\begin{align}
    \Delta_{1} &= \tfrac{1}{2}(\cohoh - \cthree)
        + \tfrac{1}{2}e^{-2\yll}(\cohoh + \cthree + 2\cohthree) , \label{eq:delta1} \\
    \Delta_{2} &= \tfrac{1}{2}(\cohoh - \cthree)
        + \tfrac{1}{2}e^{2\yll}(\cohoh + \cthree - 2\cohthree) . \label{eq:delta2} \ .
\end{align}

Both changes are derived in~\ref{app:dirac_deltas}. The double-differential cross section is the SM expression with the PDFs evaluated at the shifted momentum fractions,

\begin{equation} \label{eq:2d_dd_xsec}
\begin{aligned}
    \frac{\diff^2\sigma}{\diff Q^2\, \diff \yll} = &\ \frac{4 \pi \alpha^2}{9 s} Q^2 \sum_f A_\flavorleft(Q^2)
    \Bigl[\widetilde{f}_f(x_1, \cmunu_\flavorleft)\, \widetilde{f}_{\bar{f}}(x_2, \cmunu_\flavorleft) \\
    &+ \widetilde{f}_f(x_2, \cmunu_\flavorleft)\, \widetilde{f}_{\bar{f}}(x_1, \cmunu_\flavorleft)\Bigr]
    + (\mathrm{L} \leftrightarrow \mathrm{R}) \, .
\end{aligned}
\end{equation}

To first order,

\begin{equation} \label{eq:pdf_expansion}
    \widetilde{f}_f(x_i, \cmunu_\flavorleft) \equiv f_f(\widetilde{x_i})
    = f_f(x_i) + x_i \Delta_{i,\mathrm{L}} f'_f(x_i) \ .
\end{equation}

The expansion requires $e^{2\absyll}\abs{\cmunu} \ll 1$. The kinematic limit is $\absyll \leq \ln(\sqrt{s}/Q)$ and is $\approx 5.0$ at the \PZ pole for $\sqrt{s} = 13$\TeV. The expansion therefore holds for the full rapidity range if the laboratory-frame coefficients are well below $5\times10^{-5}$, or for coefficients well below $7\times10^{-3}$ within $\absyll < 2.5$.

\begin{figure}[t]
    \includegraphics[width=0.98\linewidth]{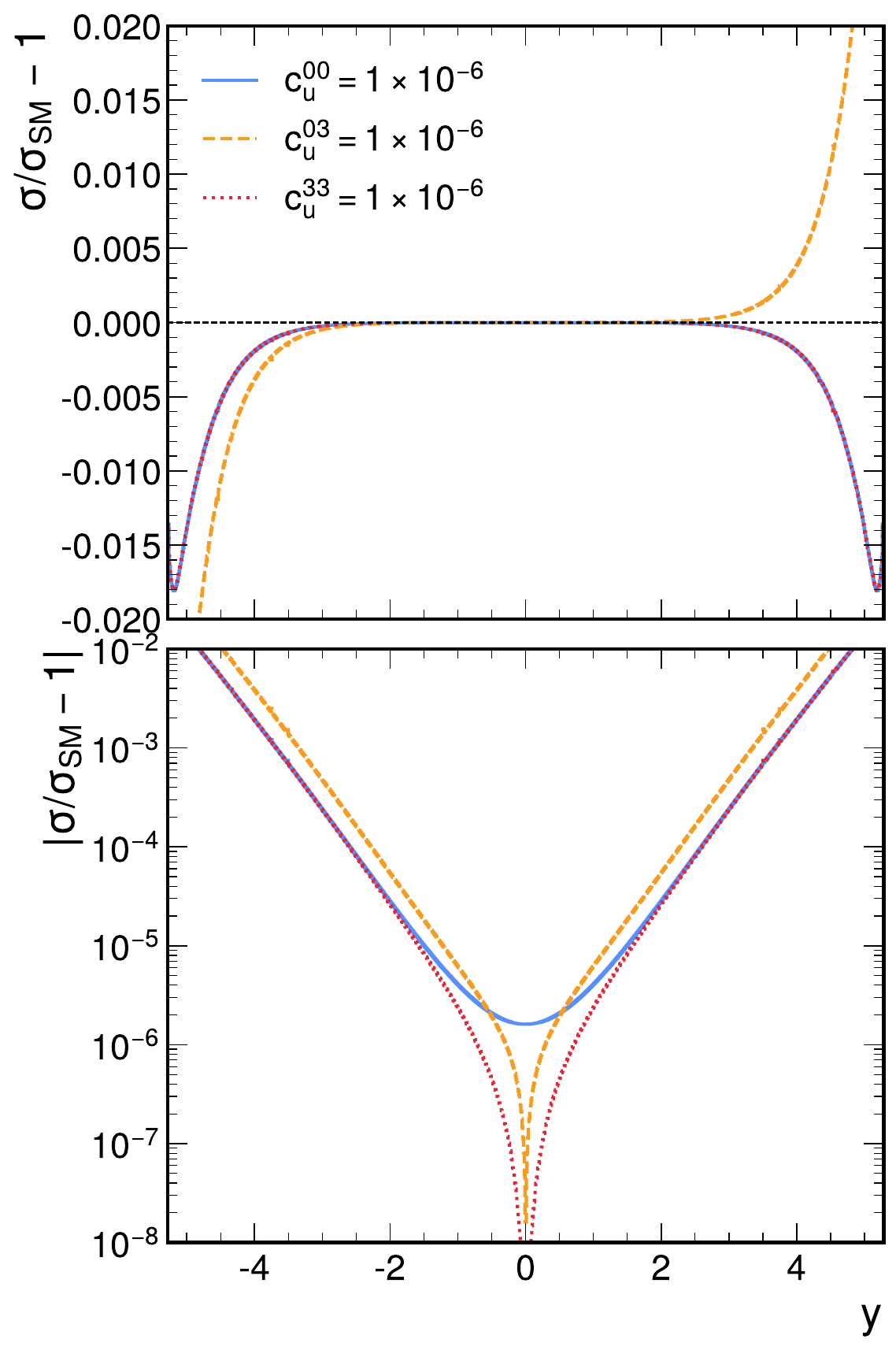}
    \caption{Fractional deviation from the SM cross section for $66\leq Q \leq 116$\GeV caused by the laboratory-frame SME coefficients over the full rapidity range. The coefficients $\cohoh_\mathrm{u}$, $\cohthree_\mathrm{u}$, and $\cthree_\mathrm{u}$ are set to $10^{-6}$. The upper panel shows the signed deviations and the lower panel shows their absolute values.}
    \label{fig:sensitivity_loss_lab}
\end{figure}

Integrating Eq.~\eqref{eq:2d_dd_xsec} over \yll reproduces both the \cohoh and \cthree terms in Eq.~\eqref{eq:1d_xsec}. The \cohthree terms integrate to zero. Figure~\ref{fig:sensitivity_loss_lab} shows the deviation from the SM cross section as a function of \yll for each u-quark laboratory-frame coefficient. The deviations caused by \cohoh and \cthree are even in \yll, whereas that caused by \cohthree is odd. Those caused by \cthree and \cohthree vanish at $\yll = 0$, and all three grow steeply towards large \absyll. The exponential factors in Eqs.~\eqref{eq:delta1} and~\eqref{eq:delta2} also appear in Ref.~\cite{jejelava2026}, which modifies the \PZ propagator to study Lorentz-violating effects on \mz.

The momentum imbalance between the two colliding quarks determines \yll. At $\yll = 0$, the colliding quarks carry equal and opposite longitudinal momenta. The coefficient \cohoh changes the energies of both quarks in the same direction, so the changes add and its effect is present at any \yll. The coefficient \cthree instead rescales the longitudinal momenta of the colliding quarks by the same factor, which cancels at $\yll=0$. The cross section is modified by \cthree only if the quark momenta are unequal and grows quadratically from $\yll=0$ for small \yll. The deviation caused by \cohthree is linear in \yll for small \yll. Because it is an odd function of \yll, measurements that are symmetric in \yll are not sensitive to its effects. Conversely, a measurement that keeps the sign of \yll will be sensitive to $\ctx_f$, $\cty_f$, $\dtx_f$, and $\dty_f$.

At large \absyll, the deviation is driven by the faster of the two quarks. Their momentum fractions differ by a factor $e^{2\absyll}$, as do the Lorentz-violating modifications of their four-momenta. To keep the mass and rapidity of the pair fixed, the slower quark's momentum fraction is shifted by a corresponding amount proportional to $e^{2\absyll}\cmunu$. Since \cohoh and \cthree contribute equally to this change, their curves in Fig.~\ref{fig:sensitivity_loss_lab} overlap while \cohthree enters with twice the weight.

The exact cancellation of \cthree at $\yll = 0$ is a result of the leading-order kinematics in which \yll fixes the ratio of the two momentum fractions. Beyond leading order, the radiation of an additional parton allows a pair at $\yll = 0$ to originate from quarks with unequal momentum fractions, which would likely restore some dependence on \cthree at central rapidity and may recover part of the sensitivity within the acceptance. Evaluating this requires Lorentz-violating QCD corrections and is beyond the scope of this work. The even and odd symmetries, in contrast, rely only on the beams being identical and hold at any order.

\section{Expected sensitivity} \label{sec:projetions}

\begin{table*}[b]
    \centering
    \renewcommand{\arraystretch}{1.25}
    \begin{tabular}{l S[table-format=1.1e-1] S[table-format=1.1e-1] S[table-format=1.1e-1] S[table-format=1.1e-1] S[table-format=1.1e-1] S[table-format=1.1e-1] c}
        & \multicolumn{3}{c}{Full \yll} & \multicolumn{3}{c}{$\absyll \leq 2.5$} & \\
        Coefficient & {$XY$} & {$XZ$, $YZ$} & {$XX-YY$} & {$XY$} & {$XZ$, $YZ$} & {$XX-YY$} & Ratio \\
        \hline
        $\coef{c}{\mu\nu}[u]$ & 4.2e-6 & 1.5e-5 & 2.8e-5 & 6.8e-5 & 2.4e-4 & 4.7e-4 & 16.4 \\
        $\coef{c}{\mu\nu}[d]$ & 1.8e-4 & 6.5e-4 & 1.3e-3 & 2.0e-3 & 7.2e-3 & 1.4e-2 & 11.0 \\
        $\coef{d}{\mu\nu}[u]$ & 5.4e-6 & 1.9e-5 & 3.7e-5 & 8.3e-5 & 2.9e-4 & 5.6e-4 & 15.4 \\
        $\coef{c}{\mu\nu}[c]$ & 8.0e-5 & 2.8e-4 & 5.4e-4 & 2.4e-4 & 8.6e-4 & 1.7e-3 & 3.1 \\
        $\coef{c}{\mu\nu}[s]$ & 1.6e-3 & 5.7e-3 & 1.1e-2 & 5.0e-3 & 1.7e-2 & 3.4e-2 & 3.1 \\
        $\coef{d}{\mu\nu}[c]$ & 8.9e-5 & 3.1e-4 & 6.0e-4 & 2.7e-4 & 9.5e-4 & 1.8e-3 & 3.1 \\
        $\coef{c}{\mu\nu}[b]$ & 5.4e-4 & 1.9e-3 & 3.7e-3 & 1.6e-3 & 5.5e-3 & 1.1e-2 & 2.9 \\
        $\coef{d}{\mu\nu}[b]$ & 5.8e-4 & 2.0e-3 & 3.9e-3 & 1.7e-3 & 5.8e-3 & 1.1e-2 & 2.9 \\
    \end{tabular}
    \caption{Projected 95\% confidence limits on the absolute values of the components $XY$, $XZ$, $YZ$, and $XX-YY$ of each coefficient, obtained by integrating Eq.~\eqref{eq:2d_dd_xsec} over all \yll and over $\absyll\leq2.5$, a typical fiducial range for ATLAS and CMS. The limits on the $XZ$ and $YZ$ components are equal. The last column is the ratio of the limit for $\absyll\leq2.5$ to that for all \yll, which is the same for all components of a coefficient.}
    \label{tab:sensitivity_ratios}
\end{table*}

We quantify the impact of restricting a measurement to a realistic experimental acceptance of $\absyll < 2.5$. We follow the setup of Ref.~\cite{lunghi2024} which derived expected limits from the cross section integrated over all \yll. The pseudo-data are the SM cross section at $\mll = \mz$ in four bins of sidereal time. Each bin holds a quarter of the events, so we take its relative statistical uncertainty to be $\sqrt{4}$ times that of the combined ATLAS $\mathrm{e}^+\mathrm{e}^-$ and $\mu^+\mu^-$ measurement~\cite{atlas_cross_section}: 0.2\,pb on 736.2\,pb. As in the last column of Table~4 of Ref.~\cite{lunghi2024}, systematic uncertainties are assumed to be fully correlated between the time bins. They then change only the normalization, which the sidereal modulation leaves unchanged, and do not contribute to the limits. We use the CT10 PDFs~\cite{CT10}, as in other projections~\cite{Kostelecky_2017,Kostelecky_2020}, evaluated with LHAPDF~\cite{LHAPDF6}, and compute their derivatives numerically. The laboratory frame is that of ATLAS, with colatitude $\chi = 43.76\degree$ and beam azimuth $\mathrm{+z} = 101.28\degree$ east of north, at $\sqrt{s} = 13\TeV$. Selecting CMS as the laboratory frame would instead use $\chi = 43.69\degree$ and $\mathrm{+z} = 281.28\degree$ east of north, flipping the signs of $c^{TX}_f, c^{TY}_f$ but affecting the projected limits by $<0.1\%$.

Each coefficient is fitted separately with all others set to zero using an Asimov dataset with pseudo-data equal to the SM prediction~\cite{asimov_fit_2011}. The fitted value is zero and the 95\% confidence limit is 1.96 times its uncertainty, taken from the covariance matrix of the fit. Table~\ref{tab:sensitivity_ratios} reports these limits for Eq.~\eqref{eq:2d_dd_xsec} integrated over all \yll and over $\absyll \leq 2.5$, together with their ratio, which is the sensitivity lost due to the \yll selection. 

The limits for all \yll can be compared with the last column of Table~4 of Ref.~\cite{lunghi2024}. We quote Asimov limits, whereas Refs.~\cite{Lunghi_2021,lunghi2024} follow the procedure of Ref.~\cite{Kostelecky_2017} and quote the median limit over pseudo-experiments which  is larger by a factor of 1.34 for a Gaussian estimator. In all other respects we have reproduced the setup of Ref.~\cite{lunghi2024} as closely as its description allows. The limits of Ref.~\cite{lunghi2024} are nevertheless 0.75 times ours. This factor is the same for all eight coefficients to within 2\% for the $XY$ component and lies between 0.7 and 0.8 for the other components, so that the dependence on the quark flavor is reproduced. Since it is common to all coefficients, it does not affect the ratios in Table~\ref{tab:sensitivity_ratios}.

The ratios show that calculations which integrate over all \yll overestimate the sensitivity of a measurement within $\absyll \leq 2.5$ by a factor of approximately 16 for the up-quark coefficients, 11 for $\cmunu[d]$, and three for the coefficients of the second and third generations. The first generation is affected the most because the valence quarks dominate the production at large \absyll. The ratios depend on the PDF set mainly for the sea quarks. With NNPDF4.0~\cite{NNPDF4.0}, the ratios decrease to 14.9 for $\cmunu[u]$, 13.9 for $\dmunu[u]$, and 9.8 for $\cmunu[d]$, about 9--11\% below their CT10 values. The ratios increase to 5.2 for $\cmunu[c]$, 5.1 for $\dmunu[c]$, and 4.9 for $\cmunu[s]$, while the ratio for each bottom-quark coefficient decreases to 2.6. For the down, strange, and bottom quarks, and for all but the up quark in the full-rapidity case, the projected limits lie at or beyond the range of validity of the expansion discussed in Sec.~\ref{section:rapidity_derivation} and should be taken as indicative. The ratios are determined by the linear dependence on the coefficients and are not affected.

The limits within $\absyll \leq 2.5$ can be compared to the constraints from ZEUS~\cite{zeus2022} in deep inelastic scattering, which exist for $\cmunu[u]$, $\cmunu[d]$, and $\cmunu[s]$. For $\cmunu[u]$ the projected limits are of similar size. For $\cmunu[d]$ and $\cmunu[s]$ the ZEUS constraints are stronger by up to a factor of 20. The reach of a measurement at the \PZ pole lies in the coefficients of the first two generations that ZEUS cannot constrain, $\dmunu[u]$, $\cmunu[c]$, and $\dmunu[c]$, for which no limits exist~\cite{Ref_LIV_tables}. For the bottom quark the sensitivity comes primarily from the left-handed coefficient which is shared with the top quark. The limits on it from top-quark pair production~\cite{cmsttbar2024} are comparable to those projected here for $XY$, $XZ$, and $YZ$ and stronger for $XX-YY$.

The same setup gives projections for the coefficients that enter only through \cohthree. Their modification of the cross section is odd in \yll and cancels if the cross section is integrated over a symmetric range of signed \yll. We divide the pseudo-data into two bins, $-2.5 < \yll < 0$ and $0 < \yll < 2.5$, in each of the four sidereal-time bins so that each of the eight bins holds one eighth of the events. We then fit each coefficient separately as for Table~\ref{tab:sensitivity_ratios}. The resulting limits are given in Table~\ref{tab:2d_limits}. The projected limits on the $TX$ and $TY$ components are equal because the two modulate with the same amplitude a quarter of a sidereal day apart.

\begin{table}[htp]
    \centering
    \renewcommand{\arraystretch}{1.25}
    \begin{tabular}{l S[table-format=1.1e-1]}
        Coefficient & {$TX$, $TY$} \\
        \hline
        $\coef{c}{\mu\nu}[u]$ & 3.1e-5 \\
        $\coef{c}{\mu\nu}[d]$ & 9.1e-4 \\
        $\coef{d}{\mu\nu}[u]$ & 3.7e-5 \\
        $\coef{c}{\mu\nu}[c]$ & 1.1e-4 \\
        $\coef{c}{\mu\nu}[s]$ & 2.2e-3 \\
        $\coef{d}{\mu\nu}[c]$ & 1.2e-4 \\
        $\coef{c}{\mu\nu}[b]$ & 6.7e-4 \\
        $\coef{d}{\mu\nu}[b]$ & 7.2e-4 \\
    \end{tabular}
    \caption{Projected 95\% confidence limits on the absolute values of the $TX$ and $TY$ components of each coefficient, which become accessible when the sign of \yll is measured, from a fit in two bins of \yll between $-2.5$ and $2.5$.}
    \label{tab:2d_limits}
\end{table}

For $\cmunu[u]$ the projected limit is a factor of two to eight stronger than the limits from ZEUS~\cite{zeus2022}, while for $\cmunu[d]$ and $\cmunu[s]$ the ZEUS limits remain the stronger ones. There are no existing limits on these components for the charm and bottom quarks or for the \dtype coefficients so a measurement that keeps the sign of \yll would constrain them for the first time. 

The projections presented here correspond to an integrated luminosity of \atlaslumi. With statistical uncertainties only, the limits scale with the inverse square root of the luminosity. The full Run~2 data set would improve them by a factor of two, and the 3000\fbinv expected at the HL-LHC by a factor of nine, provided that effects varying with sidereal time can be controlled at the same level.

The rapidity dependence can also be leveraged to increase the sensitivity to Lorentz-violating effects in experimental measurements. Because the deviation grows as $e^{2\absyll}$, events at large \absyll are the most sensitive. Extending the acceptance from $\absyll < 2.5$ to $\absyll < 3.6$, for example with electrons reconstructed in the forward calorimeters of ATLAS and CMS, would increase the average deviation by a factor of five to six for the first generation and by at least a factor of two for the other quarks. At the High-Luminosity LHC, extended tracking and upgraded calorimetry will improve reconstruction of forward electrons and muons  and further increase sensitivity. The deviation averaged over $2 < \absyll < 4.5$, the range covered by LHCb, is larger than for $\absyll < 2.5$ by a factor of about 35 for the up-quark coefficients, 25 for $\cmunu[d]$, and six for the second and third generations. The central region can serve as a reference to control systematic uncertainties as it is nearly insensitive.

\section{Summary and Conclusions}
\label{sec:conclusions}

We present a calculation of the DY cross section differential in mass and rapidity in the presence of renormalizable Lorentz-violating operators. The deviation from the SM grows exponentially with \absyll which decreases the projected experimental sensitivity due to limited detector acceptance. Compared to an integration over all \yll, restricting to $\absyll < 2.5$ weakens the projected limits by a factor of approximately 16 for $\cmunu[u]$, 15 for $\dmunu[u]$, 11 for $\cmunu[d]$, and three for the coefficients of the charm, strange, and bottom quarks.

Even with this reduced acceptance and an integrated luminosity of \atlaslumi, the projected limits for the up quark are comparable to those obtained by ZEUS~\cite{zeus2022} and stronger for the $TX$ and $TY$ components, and those for the charm quark and for the \dtype coefficients of the first two generations would be the first on the components considered here, as would those on the $TX$ and $TY$ components for the bottom quark. The loss of sensitivity can be partly recovered with larger data sets, with leptons at larger rapidities, and with a measurement in bins of \yll.

Several calculations would allow experiments to go further. The cross section differential in the decay angles of the leptons would give access to further components of \cmunu. Lorentz-violating QCD corrections would determine the dependence on \cthree at central rapidity. An estimate of the dependence of the PDFs on the coefficients, which is neglected here and in previous work, would show how far the kinematic effects dominate. A calculation of charged-current DY production differential in the kinematics of the charged lepton would open a sample an order of magnitude larger, which probes the coefficients of the left-handed quark doublets alone and therefore a combination complementary to the one constrained here.

\section*{Acknowledgments}
We thank Nathaniel Sherrill for useful feedback on the calculation and on an early version of this article. We are grateful to Nicolas Chanon for many helpful discussions of this topic and for suggestions on the scope and content of this article. We thank Ahmed Khalil for initiating our studies of Lorentz violation in Z-boson production at the LHC during his 2024 CERN Summer Student project. This work made use of resources provided by SubMIT at MIT Physics~\cite{submit2026}.

\appendix

\section{Change of variable calculations} \label{app:dirac_deltas}

\subsection{Jacobians}
The transformation from $\diff x_1 \diff x_2$ to $\diff Q^2\diff \yll$ is calculated in two steps, first from $\diff x_1 \diff x_2$ to $\diff \forwardlightcone \diff \backwardlightcone$ and then to $\diff Q^2 \diff \yll$. With \forwardlightcone and \backwardlightcone from Eqs.~\eqref{eq:forwardlc} and~\eqref{eq:backwardlc}, the first Jacobian is

\begin{equation}
\begin{aligned}
J_1 &\equiv
\begin{vmatrix}
\dfrac{\partial\forwardlightcone}{\partial x_1} & \dfrac{\partial\forwardlightcone}{\partial x_2} \\[2.5ex]
\dfrac{\partial\backwardlightcone}{\partial x_1} & \dfrac{\partial\backwardlightcone}{\partial x_2}
\end{vmatrix} \\[1ex]
&= E_p^2
\begin{vmatrix}
2 - \cohoh + \cthree & -(\cohoh + \cthree + 2\cohthree) \\[0.5ex]
-(\cohoh + \cthree - 2\cohthree) & 2 - \cohoh + \cthree
\end{vmatrix} \\[1ex]
&= s\,(1- \cohoh + \cthree)\, ,
\end{aligned}
\end{equation}

to first order in the coefficients and with $s = 4E_p^2$. With $Q^2 = \forwardlightcone\backwardlightcone$ and $\yll = \frac{1}{2}\ln(\forwardlightcone/\backwardlightcone)$, the second Jacobian is

\begin{equation}
J_2 \equiv
\begin{vmatrix}
\dfrac{\partial Q^2}{\partial\forwardlightcone} & \dfrac{\partial Q^2}{\partial\backwardlightcone} \\[2.5ex]
\dfrac{\partial \yll}{\partial\forwardlightcone} & \dfrac{\partial \yll}{\partial\backwardlightcone}
\end{vmatrix}
=
\begin{vmatrix}
\backwardlightcone & \forwardlightcone \\[1ex]
\dfrac{1}{2\forwardlightcone} & -\dfrac{1}{2\backwardlightcone}
\end{vmatrix}
= -1 \, .
\end{equation}

The full Jacobian is $\abs{J_1 J_2}$, which gives the measure

\begin{equation}
    \diff x_1 \diff x_2 = \frac{\diff Q^2\,\diff \yll}{s\,(1- \cohoh + \cthree)}\, .
\end{equation}

\subsection{Roots of the delta functions}
The delta functions inserted are $\delta(Q^2 - \hats)$ and $\delta(\yll - \haty)$. Both \hats and \haty depend on $(x_1, x_2)$ producing a unique pair of modified momentum fractions $(\hatxone, \hatxtwo)$ which define the roots of the pair of delta functions. The solutions are of the form

\begin{equation} \label{eq:livxform}
    \widetilde{x_i} = x_i(1 + \Delta_i) \ . 
\end{equation}

As before, $x_{1,2} = \sqrt{\tau} \exp (\pm \yll)$ and $\tau = Q^2/s$. Evaluated at $(\hatxone, \hatxtwo)$  Eq.~\eqref{eq:hats} reads

\begin{equation} 
\begin{aligned}
    \hats =&\ \hatxone \hatxtwo s \biggl( 1 - \frac{1}{2 \hatxone \hatxtwo} ([\hatxone + \hatxtwo]^2 \cohoh \\
    &+ [\hatxone- \hatxtwo]^2 \cthree - 2[ (\hatxone)^2 - (\hatxtwo)^2] \cohthree) \biggr) \ . 
\end{aligned}
\end{equation}

With Eq.~\eqref{eq:livxform} this is simplified to 

\begin{equation} 
\begin{aligned}
    \hats =&\ x_1 x_2 s (1  +\Delta_1)(1+ \Delta_2) \biggl( 1 - \frac{1}{2 x_1 x_2} ([x_1+ x_2]^2 \cohoh \\
    &+ [x_1- x_2]^2 \cthree - 2[x_1^2 - x_2^2] \cohthree) \biggr) \ . 
\end{aligned}
\end{equation}

The original momentum fractions can be simplified via

\begin{align}
    (x_1 + x_2)^2 &= 2 \tau(\cosh(2\yll) + 1) \ , \\
    (x_1 - x_2)^2 &= 2 \tau(\cosh(2\yll) - 1) \ , \\
    x_1^2 - x_2^2 &= 2 \tau \sinh (2\yll) \ .
\end{align}

By imposing $\delta(Q^2 - \hats)$ to first order in the coefficients we find 

\begin{equation} \label{eq:d1plusd2}
\begin{aligned}
    \Delta_1 + \Delta_2 =&\ (\cosh(2\yll) + 1) \cohoh \\
    &+ (\cosh(2\yll) - 1) \cthree - 2\sinh(2\yll) \cohthree \ .
\end{aligned}
\end{equation}

The second constraint on the shifts comes from the modified \haty. Evaluating Eq.~\eqref{eq:haty}  at $(\hatxone, \hatxtwo)$ gives 

\begin{equation} 
\begin{aligned}
    \haty =&\ \frac{1}{2} \ln \frac{\hatxone}{\hatxtwo} \\
    &+ \frac{1}{2}\sinh{\Biggl( \ln \frac{\hatxone}{\hatxtwo}\Biggr)}(\cohoh + \cthree) - \cosh{\Biggl(\ln \frac{\hatxone}{\hatxtwo}\Biggr)}\cohthree \ ,
\end{aligned}
\end{equation}

which is equivalent to

\begin{equation} 
\begin{aligned}
        \haty =&\ \frac{1}{2} \ln \frac{x_1}{x_2} + \frac{1}{2} \ln( 1+ \Delta_1) - \frac{1}{2} \ln(1 + \Delta_2) \\
        &+ \frac{1}{2}\sinh{(2\yll)}(\cohoh + \cthree) - \cosh{(2\yll)}\cohthree \ .
\end{aligned}
\end{equation}

Using $\ln (1 + \epsilon) \approx \epsilon$, this is simplified to 

\begin{equation}
\begin{aligned}
    \haty =&\ \yll + \frac{1}{2}(\Delta_1 - \Delta_2) \\
    &+ \frac{1}{2}\sinh{(2\yll )}(\cohoh + \cthree) - \cosh{(2\yll)}\cohthree \ . 
\end{aligned}
\end{equation}

Imposing $\delta(\yll - \haty)$, this gives 

\begin{equation} \label{eq:d1minusd2}
    \Delta_1 - \Delta_2 = -\sinh{(2\yll)}(\cohoh + \cthree) + 2\cosh{(2\yll)}\cohthree \ . 
\end{equation}

Combining Eqs.~\eqref{eq:d1plusd2} and~\eqref{eq:d1minusd2}, $\Delta_1$ and $\Delta_2$ are found to be Eqs.~\eqref{eq:delta1} and~\eqref{eq:delta2}.

\bibliographystyle{elsarticle-num}
\bibliography{lorentz_invariance}

\begin{thebibliography}{10}
\expandafter\ifx\csname url\endcsname\relax
  \def\url#1{\texttt{#1}}\fi
\expandafter\ifx\csname urlprefix\endcsname\relax\def\urlprefix{URL }\fi
\expandafter\ifx\csname href\endcsname\relax
  \def\href#1#2{#2} \def\path#1{#1}\fi

\bibitem{Gambini_1999}
R.~Gambini, J.~Pullin, Nonstandard optics from quantum space-time, Phys. Rev. D
  59 (1999) 124021.
\newblock \href {http://arxiv.org/abs/gr-qc/9809038}
  {\path{arXiv:gr-qc/9809038}}, \href
  {https://doi.org/10.1103/PhysRevD.59.124021}
  {\path{doi:10.1103/PhysRevD.59.124021}}.

\bibitem{Kosteleck1989}
V.~A. Kosteleck{\'y}, S.~Samuel, Spontaneous breaking of {Lorentz} symmetry in
  string theory, Phys. Rev. D 39 (1989) 683--685.
\newblock \href {https://doi.org/10.1103/PhysRevD.39.683}
  {\path{doi:10.1103/PhysRevD.39.683}}.

\bibitem{Pospelov_2014}
M.~Pospelov, C.~Tamarit, Lifshitz-sector mediated {SUSY} breaking, JHEP 01
  (2014) 048.
\newblock \href {http://arxiv.org/abs/1309.5569} {\path{arXiv:1309.5569}},
  \href {https://doi.org/10.1007/jhep01(2014)048}
  {\path{doi:10.1007/jhep01(2014)048}}.

\bibitem{Colladay_1997}
D.~Colladay, V.~A. Kostelecký, {CPT} violation and the standard model, Phys.
  Rev. D 55 (1997) 6760–6774.
\newblock \href {http://arxiv.org/abs/hep-ph/9703464}
  {\path{arXiv:hep-ph/9703464}}, \href
  {https://doi.org/10.1103/physrevd.55.6760}
  {\path{doi:10.1103/physrevd.55.6760}}.

\bibitem{Colladay_1998}
D.~Colladay, V.~A. Kostelecký, Lorentz-violating extension of the standard
  model, Phys. Rev. D 58 (1998) 116002.
\newblock \href {http://arxiv.org/abs/hep-ph/9809521}
  {\path{arXiv:hep-ph/9809521}}, \href
  {https://doi.org/10.1103/physrevd.58.116002}
  {\path{doi:10.1103/physrevd.58.116002}}.

\bibitem{Kostelecky_2020}
V.~A. Kostelecký, E.~Lunghi, N.~Sherrill, A.~Vieira, Lorentz and {CPT}
  violation in partons, JHEP 04 (2020) 143.
\newblock \href {http://arxiv.org/abs/1911.04002} {\path{arXiv:1911.04002}},
  \href {https://doi.org/10.1007/jhep04(2020)143}
  {\path{doi:10.1007/jhep04(2020)143}}.

\bibitem{Lunghi_2021}
E.~Lunghi, N.~Sherrill, A.~Szczepaniak, A.~Vieira, Quark-sector {Lorentz}
  violation in z-boson production, JHEP 04 (2021) 228, [Erratum: JHEP 07 (2024)
  167].
\newblock \href {http://arxiv.org/abs/2011.02632} {\path{arXiv:2011.02632}},
  \href {https://doi.org/10.1007/jhep04(2021)228}
  {\path{doi:10.1007/jhep04(2021)228}}.

\bibitem{Ref_LIV_tables}
V.~A. Kostelecký, N.~Russell, Data tables for {Lorentz} and {CPT} violation,
  Rev. Mod. Phys. 83 (2011) 11–31.
\newblock \href {http://arxiv.org/abs/0801.0287} {\path{arXiv:0801.0287}},
  \href {https://doi.org/10.1103/revmodphys.83.11}
  {\path{doi:10.1103/revmodphys.83.11}}.

\bibitem{jejelava2026}
J.~Jejelava, Z.~Kepuladze, Probing {Lorentz} invariance violation in z boson
  mass measurements at high-energy colliders, Phys. Rev. D 113 (2026) 075011.
\newblock \href {http://arxiv.org/abs/2504.11248} {\path{arXiv:2504.11248}},
  \href {https://doi.org/10.1103/vfjv-7v9n} {\path{doi:10.1103/vfjv-7v9n}}.

\bibitem{lunghi2024}
E.~Lunghi, N.~Sherrill, Signals of nonrenormalizable {Lorentz and CPT violation
  at the LHC}, Phys. Lett. B 862 (2025) 139366.
\newblock \href {http://arxiv.org/abs/2412.14305} {\path{arXiv:2412.14305}},
  \href {https://doi.org/10.1016/j.physletb.2025.139366}
  {\path{doi:10.1016/j.physletb.2025.139366}}.

\bibitem{atlas_cross_section}
{ATLAS Collaboration}, {Measurement of the transverse momentum distribution of
  Drell--Yan lepton pairs in proton--proton collisions at $\sqrt{s}=13$ TeV
  with the ATLAS detector}, Eur. Phys. J. C 80 (2020) 616.
\newblock \href {http://arxiv.org/abs/1912.02844} {\path{arXiv:1912.02844}},
  \href {https://doi.org/10.1140/epjc/s10052-020-8001-z}
  {\path{doi:10.1140/epjc/s10052-020-8001-z}}.

\bibitem{CT10}
H.-L. Lai, M.~Guzzi, J.~Huston, Z.~Li, P.~M. Nadolsky, J.~Pumplin, C.-P. Yuan,
  {New parton distributions for collider physics}, Phys. Rev. D 82 (2010)
  074024.
\newblock \href {http://arxiv.org/abs/1007.2241} {\path{arXiv:1007.2241}},
  \href {https://doi.org/10.1103/PhysRevD.82.074024}
  {\path{doi:10.1103/PhysRevD.82.074024}}.

\bibitem{Kostelecky_2017}
V.~A. Kosteleck\'y, E.~Lunghi, A.~R. Vieira, {Lorentz violation and deep
  inelastic scattering}, Phys. Lett. B 769 (2017) 272--280.
\newblock \href {http://arxiv.org/abs/1610.08755} {\path{arXiv:1610.08755}},
  \href {https://doi.org/10.1016/j.physletb.2017.03.047}
  {\path{doi:10.1016/j.physletb.2017.03.047}}.

\bibitem{LHAPDF6}
A.~Buckley, J.~Ferrando, S.~Lloyd, K.~Nordstr{\"o}m, B.~Page, M.~R{\"u}fenacht,
  M.~Sch{\"o}nherr, G.~Watt, {LHAPDF6: parton density access in the LHC
  precision era}, Eur. Phys. J. C 75 (2015) 132.
\newblock \href {http://arxiv.org/abs/1412.7420} {\path{arXiv:1412.7420}},
  \href {https://doi.org/10.1140/epjc/s10052-015-3318-8}
  {\path{doi:10.1140/epjc/s10052-015-3318-8}}.

\bibitem{asimov_fit_2011}
G.~Cowan, K.~Cranmer, E.~Gross, O.~Vitells, {Asymptotic formulae for
  likelihood-based tests of new physics}, Eur. Phys. J. C 71 (2011) 1554,
  [Erratum: Eur. Phys. J. C 73 (2013) 2501].
\newblock \href {http://arxiv.org/abs/1007.1727} {\path{arXiv:1007.1727}},
  \href {https://doi.org/10.1140/epjc/s10052-011-1554-0}
  {\path{doi:10.1140/epjc/s10052-011-1554-0}}.

\bibitem{NNPDF4.0}
R.~D. {Ball}, S.~{Carrazza}, J.~{Cruz-Martinez}, L.~{Del Debbio}, S.~{Forte},
  T.~{Giani}, S.~{Iranipour}, Z.~{Kassabov}, J.~I. {Latorre}, E.~R. {Nocera},
  R.~L. {Pearson}, J.~{Rojo}, R.~{Stegeman}, C.~{Schwan}, M.~{Ubiali},
  C.~{Voisey}, M.~{Wilson}, {The path to proton structure at 1\% accuracy},
  Eur. Phys. J. C 82 (2022) 428.
\newblock \href {http://arxiv.org/abs/2109.02653} {\path{arXiv:2109.02653}},
  \href {https://doi.org/10.1140/epjc/s10052-022-10328-7}
  {\path{doi:10.1140/epjc/s10052-022-10328-7}}.

\bibitem{zeus2022}
{ZEUS Collaboration}, {Search for effective Lorentz and CPT violation using
  ZEUS data}, Phys. Rev. D 107 (2023) 092008.
\newblock \href {http://arxiv.org/abs/2212.12750} {\path{arXiv:2212.12750}},
  \href {https://doi.org/10.1103/PhysRevD.107.092008}
  {\path{doi:10.1103/PhysRevD.107.092008}}.

\bibitem{cmsttbar2024}
{CMS Collaboration}, Searches for violation of {Lorentz} invariance in top
  quark pair production using dilepton events in 13 {TeV} proton-proton
  collisions, Phys. Lett. B 857 (2024) 138979.
\newblock \href {http://arxiv.org/abs/2405.14757} {\path{arXiv:2405.14757}},
  \href {https://doi.org/10.1016/j.physletb.2024.138979}
  {\path{doi:10.1016/j.physletb.2024.138979}}.

\bibitem{submit2026}
P.~Acosta, J.~Bendavid, M.~D'Alfonso, J.~Eysermans, C.~Freer, M.~Goncharov,
  M.~Heine, L.~Lavezzo, D.~Newman, M.~Moore, C.~Paus, X.~Shen, D.~Walter,
  Z.~Wang, {SubMIT}: A physics analysis facility at {MIT}, EPJ Res.
  Infrastruct. 10 (2026) 2.
\newblock \href {http://arxiv.org/abs/2506.01958} {\path{arXiv:2506.01958}},
  \href {https://doi.org/10.1007/s41781-025-00156-1}
  {\path{doi:10.1007/s41781-025-00156-1}}.

\end{thebibliography}

\end{document}